\documentclass[format=acmsmall,review=false]{acmart}
\usepackage{acm-ec-26}
\usepackage{array}
\hypersetup{keeppdfinfo}

\newtheorem{theorem}{Theorem}
\newtheorem{proposition}[theorem]{Proposition}
\newtheorem{lemma}[theorem]{Lemma}

\newcommand{\E}{\mathbb E}
\newcommand{\cA}{\mathcal A}
\newcommand{\RE}{\mathcal E}
\newcommand{\poa}{\operatorname{PoA}}

\title{Price of Anarchy in First-Price Agentic Markets under Distributional Ambiguity}
\newcommand{\loopaffiliations}{\texorpdfstring{\textsuperscript{1,2}}{}}
\newcommand{\vectoraffiliations}{\texorpdfstring{\textsuperscript{1,3}}{}}
\author{Andrey Pudovikov\loopaffiliations}
\author{Baoxiang Wang\vectoraffiliations}
\author{Hongyuan Zha\loopaffiliations}
\renewcommand{\shortauthors}{Pudovikov, Wang, and Zha}

\makeatletter
\renewcommand{\@mkauthors@i}{%
  \global\setbox\mktitle@bx=\vbox{\unvbox\mktitle@bx
    \raggedright
    {\@authorfont\def\and{\unskip,\enspace}\authors\par}
    \medskip
    {\normalfont\normalsize
      \textsuperscript{1}\,School of Data Science, The Chinese University of Hong Kong, Shenzhen\par
      \textsuperscript{2}\,Shenzhen Loop Area Institute\par
      \textsuperscript{3}\,Vector Institute\par}
    \medskip}}
\makeatother

\begin{abstract}
We derive the sharp price of anarchy for first-price auctions that assign requests to model providers.
Each provider knows its own expected reward net of cost and maximizes worst-case expected profit over forecasts that include the true conditional distribution of rival values.
Coverage $\kappa$ requires each forecast to assign every event at least a fraction $\kappa$ of its true probability conditional on the provider's own value.
The sharp welfare share at exact equilibrium is zero at $\kappa=0$, grows as $\sqrt{2\kappa}$ near zero, and reaches the Bayesian benchmark $1-1/e$ at full coverage.
Three providers suffice to approach the bound at every coverage level.
We show that with finite value sets and continuous bids, approximate equilibria exist at every positive profit tolerance. At fixed positive coverage, the welfare bound has an additive penalty proportional to that tolerance.
In two markets constructed from EmbedLLM evaluations and nine from xRouteBench, bidding incentives raise the welfare floor from task values alone by $0.1$ to $44.9$ percentage points.
\end{abstract}

\begin{document}
\begin{titlepage}
\maketitle
\thispagestyle{empty}
\end{titlepage}

\section{Introduction}
Consider a platform deciding which model should answer a programming question. A small general-purpose model may be the best choice for a routine query, while the extra cost of a specialist may be worth paying to diagnose an unfamiliar error. The platform must choose before seeing either answer. If the models belong to different providers, each provider may also be better placed than the platform to judge its chance of success and its cost of inference. A first-price \emph{agentic market} uses this private information to assign the request. Each provider can bid for the right to serve it, and the highest bidder pays its bid to the platform, answers the question and receives a reward tied to the quality of its response~\cite[Sec.~2]{trivedi}.

The specialist's value for the debugging request is its expected reward less the cost of answering. Bidding below that value leaves it a margin if it wins. Raising the bid might take a request from a less capable model, but would also reduce the specialist's profit on requests it would have won anyway. How much to offer therefore depends on how often the specialist expects to face a close competitor. A rival's model upgrade or a change in the task mix can unsettle that forecast even when the specialist knows its own value.

How much does a platform give up when providers make these bidding decisions for themselves? We count both provider profit and platform revenue, and compare their sum with the welfare of a planner who assigns each request to the provider with the highest expected reward net of cost. Our \emph{price of anarchy} (PoA) is the smallest share of the planner's expected welfare that the auction can guarantee across equilibria, with both assignments evaluated on the same distribution of requests. With a correct common prior, a bidding profile is a Bayes--Nash equilibrium if each provider chooses a best response conditional on its own value. Every such equilibrium delivers at least $1-1/e$, or about $63\%$, of the planner's welfare, even when the providers' values are correlated~\cite[Corollary~6.6]{hartline}.

We study what happens when a provider finds several forecasts of its rivals plausible. After observing its own value, it chooses a distribution over bids to maximize the lowest expected profit across those forecasts. At a \emph{robust equilibrium}, each provider's choice is optimal given how the others bid. We say that the forecasts have \emph{probability coverage} $\kappa$ if each assigns every event at least a fraction $\kappa$ of its true probability, conditional on the provider's own value. If a provider faces only low-value rivals on one request in five, for example, half coverage requires every plausible forecast to give that opportunity at least a one-in-ten chance.

\subsection{Contributions}
\begin{enumerate}
\item \textbf{The sharp price of anarchy across coverage regimes.}
If each provider's forecasts include the true conditional law and have coverage $\kappa\in[0,1]$, every exact robust equilibrium delivers at least a share $p_\kappa$ of optimal expected welfare, even with arbitrarily correlated values. At zero coverage, $p_0=0$. At positive coverage, the sharp share is the unique $p_\kappa\in(0,1)$ satisfying
\[
  -\log(1-p_\kappa)=\kappa+(1-\kappa)p_\kappa.
\]
Raising only bids below a threshold preserves part of the profit on existing wins and yields the lower bound. We construct three-provider markets whose equilibrium welfare shares approach this bound (Theorem~\ref{thm:welfare}).

\item \textbf{Existence and welfare of approximate equilibria.}
With finite value sets, continuous bids and compact forecast sets, an approximate robust equilibrium exists for every profit tolerance $\varepsilon>0$ (Theorem~\ref{thm:exist}).
The tolerance bounds the gain in worst-case expected profit from changing bids at any provider value. With $n$ providers, truth inclusion and $\kappa>0$, every such equilibrium delivers expected welfare of at least $p_\kappa M-nC_\kappa\varepsilon$, where $M$ is optimal expected welfare and $C_\kappa=-\log(1-p_\kappa)/\kappa$ (Theorem~\ref{thm:approx-poa}).

\item \textbf{Market-specific welfare bounds from bidding incentives.}
We derive a linear program that minimizes welfare subject to constraints on how often a provider can lose to rivals it could profitably outbid. The bound applies even when a provider's forecasts omit the true conditional law.
At $\varepsilon=0.0025$, the bound exceeds the welfare share from assigning each request to its lowest-value provider by $0.12$ to $44.94$ percentage points across two EmbedLLM and nine xRouteBench markets (Table~\ref{tab:market-details}).
\end{enumerate}

\subsection{Literature review}
Trivedi et al.~\cite[Proposition~2 and Appendix~B.1]{trivedi} study the same market for model responses under a correct common prior. They show how competition from a valuable runner-up strengthens the welfare guarantee and give a guarantee uniform over a family of priors. In their comparison, providers play a Bayes--Nash equilibrium for each prior in turn. In our market, a provider facing several plausible priors must choose one bidding strategy that it is willing to use across them. Table~\ref{tab:positioning} relates our bound to the Bayesian guarantees. At full coverage our matching example discretizes the correlated-value construction of Syrgkanis~\cite[Example~A.2.1]{syrgkanis}, also given by Hartline, Hoy and Taggart~\cite[Example~6.16]{hartline}.

\begin{table}[!htbp]
\caption{Welfare guarantees at exact equilibrium in single-item first-price auctions. $M$ is the expected highest value and $\alpha\in[0,1]$. The first three rows use Bayes--Nash equilibrium. We derive the last two bounds for interim max--min equilibria with arbitrary correlation. Sharp bounds give the infimum over markets in the indicated class admitting an exact equilibrium.}
\label{tab:positioning}
\centering\small
\begin{tabular}{@{}>{\raggedright\arraybackslash}p{0.29\linewidth}>{\raggedright\arraybackslash}p{0.43\linewidth}>{\raggedright\arraybackslash}p{0.20\linewidth}@{}}
\hline
Result & Beliefs and assumptions on values & Welfare guarantee\\
\hline
Correlated Bayesian benchmark~\cite{hartline,syrgkanis} & Correct common prior, arbitrary correlation & $1-1/e$ (sharp)\\[3pt]
Jin and Lu~\cite{jinlu} & Correct common prior, independent values & $1-1/e^2$ (sharp)\\[3pt]
Trivedi et al.~\cite{trivedi} & Correct common prior, runner-up value at least $\alpha M$ almost surely & $1-(1-\alpha)/e$\\[3pt]
Fixed-bid deviation & Multiple priors, truth inclusion, coverage $\kappa$ & $1-e^{-\kappa}$\\[3pt]
This paper & Truth inclusion and coverage $\kappa\in[0,1]$ & $p_\kappa$ (sharp)\\
\hline
\end{tabular}
\end{table}

Gretschko and Mass~\cite[Sec.~2 and Propositions~1--2]{gretschko} obtain an efficient worst-case equilibrium in a first-price auction. Bidders' private values are independent draws from a distribution with a known mean and a known finite set of possible values. Their bidders consider pairs consisting of beliefs and a symmetric equilibrium strategy, and evaluate each pair by the profit of a best reply to it. Their equilibrium requires the same pair to be worst for every valuation. Their efficiency result uses a tie rule favoring higher values. In our model, each bidder evaluates the same bid distribution against the same rival strategies as it varies its forecast. A bidder can therefore know it has a valuable task and still prefer to let a weaker rival serve it.

Other work traces the effects of ambiguous beliefs through bids and revenue. Lo~\cite[Proposition~1]{lo} studies equilibrium bids under uncertainty about the distribution of independent private values. Laohakunakorn, Levy and Razin~\cite[Proposition~1(i)]{ambiguity-correlation} study two bidders with binary private values and known marginals. Under ambiguity about correlation, the equilibrium distribution of first-price bids first-order stochastically dominates the distribution under known independence. Qu et al.~\cite[Sec.~2.1]{qu} optimize an individual advertiser's bid under uncertainty about its own value and the highest competing bid. Hwang, Koh and Baik~\cite{hwang} define bidders' ambiguity sets by a divergence from the seller's belief. For a given reserve price, the first-price auction maximizes seller revenue in their class of efficient mechanisms without transfers to losing bidders. For task allocation, the welfare consequence of a change in bids depends on which provider wins and what value it can deliver.

Markets in which the platform \emph{pays} a model to serve a request give providers different incentives. Rontogiannis, Artola Velasco and Gomez Rodriguez~\cite[Theorem~2]{reliable-inference} study a repeated reverse second-price auction. A provider maximizes worst-case expected utility by bidding its current cost estimate when it knows neither how many queries remain nor its rivals' cost and quality distributions. Chen et al.~\cite[Theorem~4.8]{error-aware-routing} bound the expected welfare loss in a reverse auction by an additive term that depends on errors in predicting and evaluating answer quality. In the agentic market we study, a provider knows its own expected net reward and pays for the right to collect it. Uncertainty about competition alone can then change which model answers a request.

\section{Agentic market model and robust equilibrium}
\subsection{Task values and the first-price rule}
A platform awards a single task to one of $n\ge2$ providers. When competing bids are private, a first-price auction lets the winner check the amount it owes against its own bid~\cite{credible,trivedi}. A second-price auction would admit an efficient truthful equilibrium even under ambiguity, although the winner would need evidence of the highest losing bid to verify its charge. Under first-price payment, a winning provider keeps the difference between its value and its bid, giving it a reason to shade its bid according to the competition it expects.

All distributions below are conditional on the public information about the task. Provider $i$ privately observes its value $v_i$ in a finite set $T_i\subset[0,\bar v]$ with finite positive upper bound $\bar v$. Let $P$ be the joint distribution of the providers' values $V=(V_1,\ldots,V_n)$ and write $P_i(\cdot\mid v_i)$ for the conditional law of rival values whenever $v_i$ has positive probability. A difficult prompt may be costly for several providers, so we allow these values to be correlated. If $Z_i$ denotes provider $i$'s reward from the task less its execution cost, our private-value assumption is $\E[Z_i\mid V]=V_i$. A provider's own value thus summarizes its expected net reward even if it were to learn its rivals' values.

Provider $i$ can submit any bid in $B_i(v_i)=[0,v_i]$. At bid profile $b$, the task goes to a highest bidder, with ties settled by a measurable rule announced in advance. Write $x_i(b)$ for the resulting winning probabilities, which sum to one. At value profile $v$, provider $i$'s profit $u_i$, platform revenue $R$ and the net value $W$ of the assignment satisfy
\begin{align}
 u_i(v_i,b)&=(v_i-b_i)x_i(b),\qquad R(b)=\max_j b_j,\label{eq:profit}\\
 W(v,b)&=\sum_i v_ix_i(b)=R(b)+\sum_i u_i(v_i,b).\label{eq:welfare}
\end{align}

\subsection{Conditional distributional ambiguity}
After observing $v_i$, bidder $i$ considers a nonempty compact set $\cA_i(v_i)$ of distributions over rival values $T_{-i}=\prod_{j\ne i}T_j$. The sets, collectively denoted by $\cA$, are fixed before bidding. Across forecasts a bidder faces the same rival strategies, but the frequency with which it expects to encounter particular competitors' values can change.

We measure ambiguity relative to the true conditional law. At each type with $\Pr_P(V_i=v_i)>0$, we assume
\begin{equation}
 P_i(\cdot\mid v_i)\in\cA_i(v_i),\qquad
 Q(t_{-i})\ge\kappa P_i(t_{-i}\mid v_i)
 \quad\text{for all }Q\in\cA_i(v_i),\ t_{-i}\in T_{-i}.
 \label{eq:dom}
\end{equation}
The first condition, \emph{truth inclusion}, says that the forecasts available to a provider include the true conditional law. The second, \emph{probability coverage}, limits how much any of them can discount an event that occurs under that law. The parameter $\kappa$ ranges from zero to one. At $\kappa=0$, truth inclusion alone allows some forecasts to rule out events with positive true probability. At intermediate coverage, every forecast retains at least a fraction $\kappa$ of each true event's probability. At $\kappa=1$, every forecast coincides with the truth. Equivalently, for $\kappa<1$, coverage means that each forecast $Q$ contains a common share $\kappa$ of the true conditional law. The remaining mass can vary by forecast, so $Q=\kappa P_i(\cdot\mid v_i)+(1-\kappa)H_Q$ for some distribution $H_Q$ (the contamination form of Huber~\cite[p.~73]{huber}).

Providers need only their own forecast sets to choose bids, while evaluating the welfare guarantee requires the analyst to relate those forecasts to $P$.

\subsection{Robust best responses and equilibrium existence}
Let $\Delta(S)$ denote the Borel probability distributions on $S$. A strategy profile $\sigma$ specifies a bid distribution $\sigma_i(v_i)\in\Delta([0,v_i])$ for each bidder and type. The bidders randomize independently conditional on their values. Holding the rivals' strategies $\sigma_{-i}$ fixed, a bidder evaluates a bid distribution $a\in\Delta([0,v_i])$ by its least expected profit across plausible laws. Its expected profit under $Q$ and its robust payoff are, respectively,
\begin{align}
 U_i^Q(a,\sigma_{-i}\mid v_i)
 &=\E_{V_{-i}\sim Q,\,B_i\sim a,\,B_{-i}\sim\sigma_{-i}(V_{-i})}
           [u_i(v_i,B)],\label{eq:utility}\\
 L_i(a,\sigma_{-i}\mid v_i)&=\min_{Q\in\cA_i(v_i)}U_i^Q(a,\sigma_{-i}\mid v_i).
 \label{eq:robust}
\end{align}
As in the mixed equilibrium of Kajii and Ui~\cite[Eq.~(4) and Definition~1]{kajii}, the bidder commits to $a$ before the worst-case law is chosen, so the same forecast evaluates all bids in the mixture.

A profile $\sigma$ is an \emph{interim $\varepsilon$-robust equilibrium} if, after observing its value, each bidder can improve its robust payoff by at most $\varepsilon\ge0$. For every $i$ and $v_i\in T_i$, this requires
\begin{equation}
 L_i(\sigma_i(v_i),\sigma_{-i}\mid v_i)
 \ge \sup_{a\in\Delta([0,v_i])}L_i(a,\sigma_{-i}\mid v_i)-\varepsilon.
 \label{eq:equilibrium}
\end{equation}
Because a rival can assign probability to a value that never occurs under $P$, we require a best response within tolerance at every type in $T_i$. Truth inclusion and coverage apply at types of positive true probability. We measure $\varepsilon$ in units of profit and write $\RE_\varepsilon(\cA)$ for the profiles satisfying \eqref{eq:equilibrium}, with $\RE(\cA)=\RE_0(\cA)$ for exact equilibria.

Even with known values, a bidder facing a rival who bids zero may prefer successively smaller positive bids to sharing a tie at zero. The supremum in \eqref{eq:equilibrium} can then be unattainable, which motivates allowing a positive tolerance.

\begin{theorem}[Approximate-equilibrium existence]\label{thm:exist}
For finite value sets, continuous bids $B_i(v_i)=[0,v_i]$, and nonempty compact conditional ambiguity sets, $\RE_\varepsilon(\cA)\ne\varnothing$ for every $\varepsilon>0$.
\end{theorem}
To prove existence, we first restrict bids to a common grid on which the game admits an exact robust equilibrium. Against rivals on that grid, rounding a bid up preserves its wins and costs at most one grid step in additional payment. When the rounded bid exceeds the bidder's value, even winning with the original bid would earn less than one grid step in profit. This bounds the gain available from any continuous deviation, including a mixed one (Appendix~\ref{app:raise}).

\section{The price of anarchy under distributional ambiguity}
The planner who assigns each task to a highest-value provider achieves expected welfare $M(P)=\E_P[\max_i V_i]$, which we assume is positive. We compare the auction with that planner under the same law $P$. At profit tolerance $\varepsilon$, the fraction of this benchmark that the auction guarantees is
\begin{equation}
 \poa_\varepsilon(\cA,P)=\inf_{\sigma\in\RE_\varepsilon(\cA)}
                   \frac{\E_{P,\sigma}W(V,B)}{M(P)}.
 \label{eq:poa}
\end{equation}
Theorem~\ref{thm:exist} ensures that this infimum ranges over a nonempty set for every $\varepsilon>0$. In markets admitting an exact robust equilibrium we write $\poa(\cA,P)=\poa_0(\cA,P)$.

\subsection{A sharp PoA guarantee}
\begin{figure}[htbp]
\centering
\includegraphics[width=0.68\linewidth]{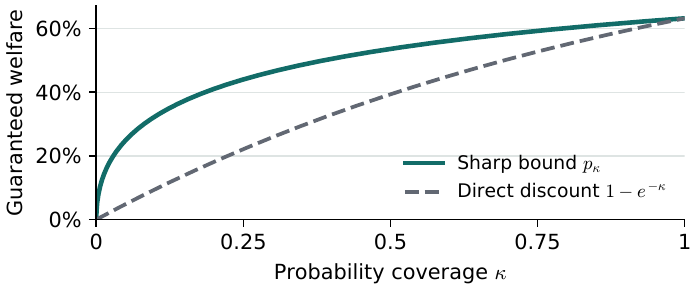}
\caption{Guaranteed welfare as a fraction of the efficient benchmark. The solid curve gives the sharp bound in Theorem~\ref{thm:welfare}. The dashed curve discounts the entire deviation payoff. Both start at zero and reach $1-1/e$ at full coverage.}
\Description{Two curves rise from zero to about 0.63 as coverage increases from zero to one. The sharp guarantee lies above the direct discount at every interior coverage level.}
\label{fig:coverage-guarantees}
\end{figure}

\begin{samepage}
\begin{theorem}[Sharp PoA guarantee]\label{thm:welfare}
Let $\kappa\in[0,1]$. Set $p_0=0$ and, for $\kappa>0$, let $p_\kappa\in(0,1)$ solve
\begin{equation}
 -\log(1-p_\kappa)-(1-\kappa)p_\kappa=\kappa.
 \label{eq:sharp}
\end{equation}
Every market satisfying \eqref{eq:dom} and admitting an exact robust equilibrium has
\begin{equation}
 \poa(\cA,P)\ge p_\kappa.
 \label{eq:main}
\end{equation}
For every $\kappa\in[0,1]$ and $\delta>0$, some three-bidder market with finite types and continuous bids satisfies \eqref{eq:dom} and admits an exact robust equilibrium with welfare ratio at most $p_\kappa+\delta$. Thus the sharp worst-case ratio is $p_\kappa$, with
\[
 p_1=1-1/e,\qquad p_\kappa\sim\sqrt{2\kappa}\quad(\kappa\downarrow0).
\]
\end{theorem}
\end{samepage}
Figure~\ref{fig:coverage-guarantees} compares two welfare guarantees. Testing whether a provider can profit from switching to a fixed bid gives $1-e^{-\kappa}$, which is only of order $\kappa$ near zero because coverage discounts the entire deviation payoff (Appendix~\ref{app:raise}).

\paragraph{From bidding incentives to welfare.}
A provider with value $v$ that switches to a fixed bid $b<v$ wins whenever every equilibrium bid falls below $b$. It can secure the same wins by drawing its usual bid $B_i$ and raising it to $b$ whenever $B_i<b$. The advantage of this deviation is that, in every outcome, it also preserves at least a fraction $1-b/v$ of the original profit. Since that part is available under every forecast, we need the coverage factor $\kappa$ only to bound the remaining profit.

\begin{lemma}[A deviation that preserves equilibrium profit]\label{lem:raise}
Fix an exact robust equilibrium and a bidder $i$ of value $v>0$ with $\Pr_P(V_i=v)>0$. Let $U_i(v)=\E[u_i(v,B)\mid V_i=v]$. Under \eqref{eq:dom} with $0<\kappa\le1$, for every $b\in[0,v)$,
\begin{equation}
 U_i(v)\ge g_v(b)\Pr(R<b\mid V_i=v),\qquad
 g_v(b)=\frac{\kappa(v-b)}{\kappa+(1-\kappa)b/v}.
 \label{eq:raise}
\end{equation}
\end{lemma}
Related upward deviations have been used to analyze recommended bids under complete information~\cite[Lemma~2]{feldman-lucier-nisan}, bound winning bids across information structures~\cite[Lemma~1]{bergemann-brooks-morris}, and exploit a lower bound on the runner-up's value~\cite[Lemma~E.2]{trivedi}. Here the gain above the preserved profit is nonnegative under every forecast. Applying coverage to that gain before taking the worst case gives the denominator in $g_v$ (Appendix~\ref{app:raise}).

\begin{proof}[Proof of Theorem~\ref{thm:welfare}]
At $\kappa=0$, nonnegative welfare gives the lower bound $p_0=0$. For $\kappa>0$, the left side of \eqref{eq:sharp} is strictly increasing from zero to infinity as $p$ ranges from zero to one, so $p_\kappa$ exists and is unique.
For every $v>0$, its defining equation gives
\[
 \int_0^{p_\kappa v}\frac{dy}{g_v(y)}
 =\frac{-\log(1-p_\kappa)-(1-\kappa)p_\kappa}{\kappa}=1.
\]
Dividing \eqref{eq:raise} by $g_v(b)$ and integrating over $b\in[0,p_\kappa v]$ leaves $U_i(v)$ on the left. On the right, the integral measures how far the realized revenue $R$ falls below the threshold $p_\kappa v$, yielding
\begin{equation}
 U_i(v)\ge\E[(p_\kappa v-R)_+\mid V_i=v],
 \qquad z_+=\max\{z,0\}.
 \label{eq:interim}
\end{equation}
At $v=0$, both sides vanish. When we average over values and sum across bidders, the sum of nonnegative shortfalls includes the shortfall for a highest-value bidder in each realization. Writing $V^*=\max_i V_i$ and adding revenue as in \eqref{eq:welfare}, we obtain
\[
 \E W\ge\E[R+(p_\kappa V^*-R)_+]
       \ge p_\kappa M(P).
\]
As $\kappa\downarrow0$, \eqref{eq:sharp} implies $p_\kappa\to0$. Expanding gives $\kappa=\kappa p_\kappa+p_\kappa^2/2+O(p_\kappa^3)$, hence $p_\kappa\sim\sqrt{2\kappa}$. Proposition~\ref{prop:tight} supplies the matching upper bound throughout $[0,1]$.
\end{proof}

\begin{proposition}[Tightness]\label{prop:tight}
For every $\kappa\in[0,1]$ and integer $N\ge1$, there is a three-bidder market with finite value sets, continuous bids in $[0,v_i]$, $M(P)=1$, and ambiguity sets satisfying \eqref{eq:dom}, with an exact robust equilibrium such that
\[
 p_\kappa\le\E W\le p_\kappa+\frac1N.
\]
\end{proposition}
The guarantee holds for every announced tie rule. To approach it, we give priority at ties to a provider worth one and let it face two rivals that share a value and bid that value. The first provider bids zero because, under one of its plausible forecasts, every higher bid earns at most what it can earn at zero. Under the true law, some higher bids would have captured tasks that go to less valuable rivals. The \hyperref[proof:tight]{proof of Proposition~\ref*{prop:tight}} gives the construction. The stronger Bayesian guarantee for independent private values at full coverage~\cite{jinlu} illustrates why the correlation between the two rivals matters for sharpness.

\subsection{PoA of approximate equilibria}
How much welfare do we give up by allowing each type to forgo a small amount of profit? The relevant scale is the aggregate profit tolerance relative to the welfare available from efficient assignment.

\begin{samepage}
\begin{theorem}[Approximate-equilibrium PoA]\label{thm:approx-poa}
Assume \eqref{eq:dom} and let $\varepsilon>0$. At $\kappa=0$, the sharp worst-case guarantee is zero. For $0<\kappa\le1$, define
\[
 C_\kappa=\frac{-\log(1-p_\kappa)}{\kappa}.
\]
Then
\begin{equation}
 \poa_\varepsilon(\cA,P)
 \ge\max\left\{0,p_\kappa-\frac{nC_\kappa\varepsilon}{M(P)}\right\}
 \ge\max\left\{0,p_\kappa-\frac{n\varepsilon}{\kappa M(P)}\right\}.
 \label{eq:approx-poa}
\end{equation}
\end{theorem}
\end{samepage}
The zero-coverage guarantee follows from nonnegative welfare and is sharp because exact equilibria also satisfy every positive profit tolerance.

Coverage can differ across a provider's own values. Let $k_i(v)$ be the coverage at a positive-probability type and $\varepsilon_i(v)$ its allowed profit error. Put $z_i(v)=p_{k_i(v)}v$ and $d_i(v)=C_{k_i(v)}\varepsilon_i(v)$ when $v>0$ and $k_i(v)>0$. Otherwise set both terms to zero. Under truth inclusion, applying the interim inequality in Appendix~\ref{app:raise} at this type gives
$U_i(v)+d_i(v)\ge\E[(z_i(v)-R)_+\mid V_i=v]$.
At the remaining types the inequality follows from nonnegative profit. Averaging over values and adding revenue to the sum of these inequalities gives the following bound, since $R+\sum_i(z_i(V_i)-R)_+\ge\max_i z_i(V_i)$ in each realization,
\begin{equation}
 \frac{\E W}{M(P)}\ge
 \frac{\E[\max_i z_i(V_i)]-\sum_i\E[d_i(V_i)]}{M(P)}.
 \label{eq:type-coverage}
\end{equation}
Using each type's own coverage preserves the contribution of well-covered types, and weighting its allowed profit error by its frequency limits the influence of a rare type. Nonnegative welfare gives a floor of zero whenever the right side is negative.

When providers observe the task category $X$ before bidding, we can apply the guarantee within each category. If $M_x=\E[\max_i V_i\mid X=x]$ and $f_x$ is the fraction guaranteed at that category's coverage and tolerance, averaging $\E[W\mid X=x]\ge M_xf_x$ gives an overall fraction of at least $\E[M_X f_X]/\E[M_X]$. Each category thus enters in proportion to its share of optimal welfare, with zero weight when $M_x=0$.

\section{Experiments}\label{sec:experiments}
Suppose a platform receives more short programming exercises and fewer unfamiliar debugging requests. Providers differ in capability and cost. We ask what welfare the platform can guarantee across equilibria and how bidding against several plausible task mixes can change which provider serves a request.

Two datasets let us compare providers on the same request. EmbedLLM~\cite{embedllm,embedllm-data} records whether each model answered correctly. xRouteBench~\cite{xroutebench,xroutebench-data} records task scores and token use, which we use to estimate answer quality and serving cost. Across the three research questions (RQs), synthetic markets illustrate the worst case and isolate a change in bidding, while markets built from model responses show how welfare guarantees and assignments vary across task mixes.

\subsection{RQ1. How closely can a finite market approach the worst case?}\label{sec:sharp-illustration}
In the three-provider market of Proposition~\ref{prop:tight}, the provider that could serve every task optimally bids zero and wins ties. Its two rivals bid their common value. A higher bid could win more tasks, but under one plausible forecast the profit on those new wins would at most cover the extra payment on tasks the provider already wins.

\begin{figure}[!htbp]
\centering
\includegraphics[width=0.82\linewidth]{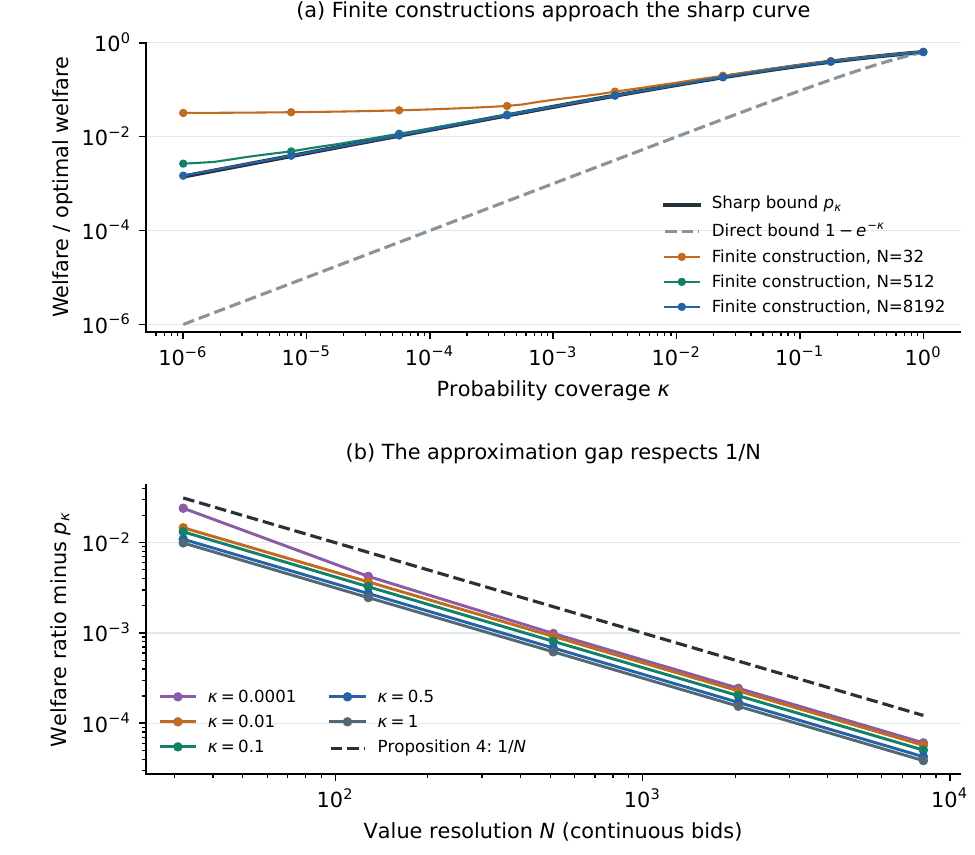}
\caption{Convergence to the sharp welfare bound. (a) Equilibrium welfare shares on three rival-value grids, compared with the sharp bound $p_\kappa$ and the fixed-bid bound $1-e^{-\kappa}$. (b) The gap $\E W/M(P)-p_\kappa$ on logarithmic axes. Each color fixes $\kappa$. The gap falls as the rival-value grid gets finer. The dashed line is the $1/N$ ceiling from Proposition~\ref{prop:tight}.}
\Description{The upper panel compares three finite grids with the analytical bound. The lower panel shows that the gap to the bound decreases with grid resolution at all five plotted coverage levels.}
\label{fig:sharp-validation}
\end{figure}

Figure~\ref{fig:sharp-validation}(a) shows the finite markets approaching the sharp welfare curve as the rivals' value grid gets finer. Panel (b) shows the remaining gap above the bound. Follow one color to hold $\kappa$ fixed. Moving right increases $N$ and reduces the grid spacing $1/N$, while bids stay continuous. Rounding the rivals' shared value up adds at most $1/N$ to the welfare ratio. The points fall below that dashed ceiling and descend roughly in parallel with it.

\subsection{RQ2. What can a platform guarantee for a given group of models?}\label{sec:rq2}
If several providers can answer a request equally well at similar cost, the choice among them has little effect on welfare. We therefore take as a baseline the net value the platform would obtain by assigning \emph{every} request to its least valuable provider~\cite[Eq.~(3)]{trivedi}. This gives a lower bound on welfare for any assignment. The question is whether providers' incentives rule out some of the mistakes that make this baseline low.

In the simulated auctions, informed providers know the evaluation mix and fixed-prior providers use one forecast. Under \emph{distributionally robust optimization} (DRO), providers choose bid distributions to maximize their worst-case expected profit across a range of mixes. We certify a profile by checking how much a provider could gain by changing its bid distribution at any of its values, using that provider's own profit criterion. The least efficient certified profile gives an \emph{upper} bound on that treatment's approximate PoA, since other equilibria may yield lower welfare.

In EmbedLLM, we estimate each provider's chance of a correct answer from similar prompts and subtract a cost proxy based on model size. Each provider sees its own value and the task category. Within a category we vary how often the two best models are close competitors (the \emph{gap} shift) or how often the first model has a large advantage over its strongest rival (the \emph{margin} shift). The mixture weight $w$ controls each shift. We use $w=0.7$ as the fixed prior and $[0.1,0.9]$ as the range of plausible weights. For both shifts, the same endpoint ($w=0.9$) gave fixed-prior bidding lower welfare on the calibration prompts and was selected for evaluation.

In xRouteBench's generic text track, we estimate value from expected scores and serving expenses at the listed token prices. We use three provider trios with similar average scores, different serving costs or different strengths across domains. For each trio we vary the mix of benchmarks within coding, mathematics and knowledge, giving nine markets.

We compute coverage from the conditional forecast endpoints (Appendix~\ref{app:experimental-metric}). The coverage theorem applies to both EmbedLLM shifts and to the mathematics and knowledge markets in xRouteBench. Within each of these markets, allowing coverage to vary by provider value strengthens the guarantee, although even this bound lies below what the least valuable provider delivers. In all three coding markets, one benchmark accounts for so much of the traffic that some conditional distributions of rival values fall outside the specified forecasts. The coverage theorem then gives no guarantee for the evaluation mix.

We can still use the providers' incentives in a specified market. Suppose a provider whose value exceeds $t$ repeatedly loses to rivals worth at most $t$. Since they bid at most their values, it could capture all those tasks by raising its bid just above $t$, at the cost of a higher payment on some tasks it already wins. If the gains exceed that cost by more than the profit tolerance under every plausible forecast, such an assignment cannot arise in equilibrium. We obtain an \emph{allocation bound} by minimizing welfare over assignments consistent with these bidding incentives (Appendix~\ref{app:experimental-metric}).

The allocation bound improves the value-only floor in every market (Table~\ref{tab:market-details}). The same trio illustrates how much the gain can depend on the task. For providers with different domain strengths, bidding incentives barely move the floor on knowledge questions and raise it by about 45 percentage points on coding questions.

Could bidders sustain assignments close to those floors? We restarted the search from bids that favored low-value winners. In the coding market with different domain strengths, a low-welfare start gave a provider a large incentive to change its bid. After adjustment, even the least efficient certified profile remained close to efficient assignment. The expanded search found no certified profile close to its allocation bound in any market. Whether other equilibria approach those bounds remains open (Appendix~\ref{app:experimental-metric}).

\begin{table}[!htbp]
\caption{Welfare as a percentage of efficient assignment at profit tolerance $\varepsilon=0.0025$. Lower bounds are rounded down. Dashes mark a failure of truth inclusion. The last columns give the lowest certified welfare before and after adding adverse starts on the standard bid grid. Earlier results include the matching broad-interval searches for the EmbedLLM margin shift. We select the least efficient certified profile within each public category before pooling welfare.}
\label{tab:market-details}\label{tab:model-guarantees}
\centering\small
\setlength{\tabcolsep}{4.8pt}
\begin{tabular}{@{}lrrrrrr@{}}
\hline
 & \multicolumn{2}{c}{Coverage guarantee} & \multicolumn{2}{c}{Assignment guarantee} & \multicolumn{2}{c}{Lowest found}\\
\cline{2-3}\cline{4-5}\cline{6-7}
Market or provider trio & Common & By type & Value only & Allocation & Earlier & Expanded\\
\hline
\multicolumn{7}{@{}l}{\itshape EmbedLLM}\\
Gap shift & 8.60 & 42.41 & 63.26 & 64.87 & 99.29 & 99.29\\
Margin shift & 7.10 & 46.38 & 57.64 & 63.13 & 98.48 & 98.48\\
\noalign{\smallskip}
\multicolumn{7}{@{}l}{\itshape xRouteBench, mathematics}\\
Different costs & 20.53 & 43.82 & 70.62 & 71.41 & 98.58 & 98.58\\
Similar scores & 20.05 & 36.20 & 67.09 & 68.81 & 99.41 & 99.41\\
Different domain strengths & 19.75 & 51.12 & 77.32 & 78.80 & 99.26 & 99.24\\
\noalign{\smallskip}
\multicolumn{7}{@{}l}{\itshape xRouteBench, knowledge}\\
Different costs & 19.05 & 27.64 & 75.69 & 77.45 & 98.54 & 98.54\\
Similar scores & 21.42 & 27.39 & 81.91 & 82.47 & 98.77 & 98.74\\
Different domain strengths & 18.95 & 27.73 & 80.72 & 80.84 & 99.15 & 99.15\\
\noalign{\smallskip}
\multicolumn{7}{@{}l}{\itshape xRouteBench, coding}\\
Different costs & --- & --- & 85.14 & 88.10 & 99.24 & 99.24\\
Similar scores & --- & --- & 43.76 & 66.72 & 97.42 & 97.42\\
Different domain strengths & --- & --- & 19.27 & 64.21 & 99.23 & 99.21\\
\hline
\end{tabular}
\end{table}

Widening the EmbedLLM margin market's forecast interval brings both extreme task mixes into the forecast set. It also lowers the allocation guarantee at the original mix by about 6.5 percentage points, because a profitable bid change has to work across more forecasts (Appendix~\ref{app:ambiguity-width}).

\subsection{RQ3. When does robust bidding change who serves a request?}\label{sec:rq3}
To isolate a bidding decision that changes an assignment, we give one provider value one on every task. Its two rivals bid their common value, which is either zero, one half or one. A bid just above zero wins against the weakest rivals at almost no cost. A bid just above one half also wins against moderately capable rivals, while roughly halving the provider's profit on tasks it would already win. As the mixture weight $w$ rises, moderate competition becomes rarer and the higher bid less attractive. At $w=0.6$, the two bids yield the same limiting profit, yet the low bid sends roughly a quarter of requests to rivals worth half as much.

\begin{figure}[htbp]
\centering
\includegraphics[width=0.82\linewidth]{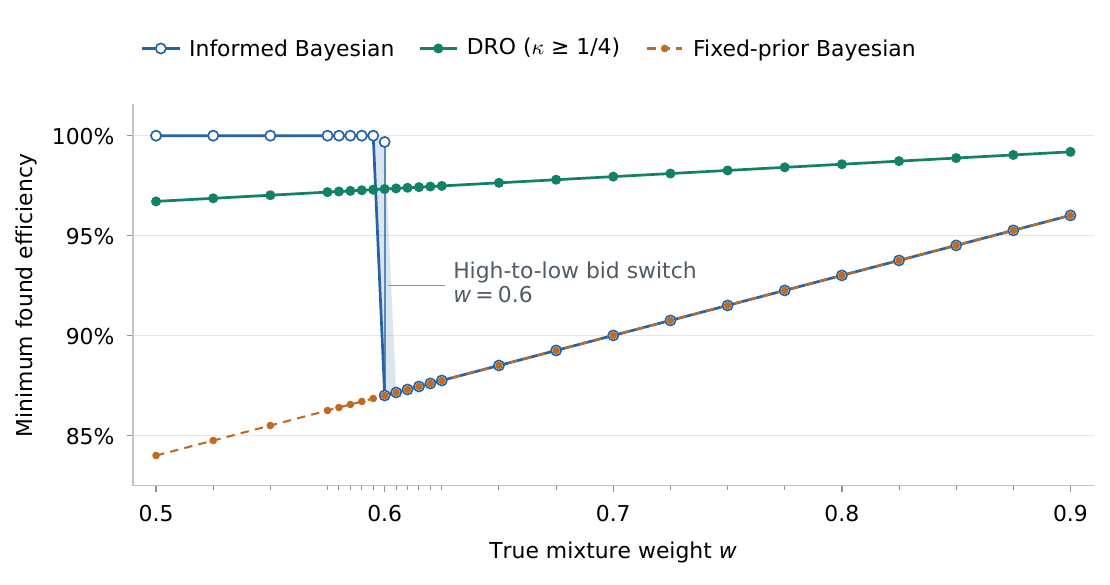}
\caption{Assignment welfare when moderately capable rivals become rarer. With rivals bidding their values, the high bid gives the greater limiting profit below $w=0.6$ and the low bid above it. The fixed prior favors a low bid throughout, while robust bidding favors a mixture. Lines show the lowest efficiency found across two certified starts at each weight. Shading and the vertical segment show the range across starts.}
\Description{Welfare under informed, fixed-prior and robust bidding is plotted against the true mixture weight. At weight 0.5 the lowest robust welfare share is about 13 percentage points above the lowest fixed-prior share. The informed provider switches bids at weight 0.6.}
\label{fig:weight-sweep}
\end{figure}

The fixed forecast favors the low bid. At the endpoints of the robust forecast interval, different bids are more profitable. A robust provider balances profits across the endpoints by mixing, with more weight on the high bid. At $w=0.5$, where moderate competition is most frequent within the interval, the least efficient certified robust profile delivers about 13 percentage points more of optimal welfare than its fixed-prior counterpart (Figure~\ref{fig:weight-sweep}). The gain persists when the rivals' values sometimes differ or the strongest provider changes identity. It nearly disappears when the two component distributions give more similar incentives (Appendix~\ref{app:synthetic-laws}).

The model-evaluation markets show smaller and more varied effects. At the calibration-selected mix, robust bidding improves the lowest certified welfare in the EmbedLLM margin market by 0.30 percentage points on the standard grid. The gap-shift comparison is less clear, with a paired interval that includes zero (Table~\ref{tab:embed-guarantees}). In xRouteBench, gains and losses are each under half a percentage point, and a finer search can change the sign (Appendix~\ref{app:xroute}). These comparisons construct the rival-value distributions on the evaluation queries.

\begin{samepage}
For the xRouteBench trio with different costs, we also fitted the bidding policies on historical queries and froze them before evaluating the released test panel. Table~\ref{tab:frozen-policy} compares them with two direct routing rules. One always picks the provider with the highest historical mean net reward for the task family. The other picks a provider with the highest estimated game value on each query, breaking ties uniformly. It uses the same clipped and rounded values as the bidders and gives the assignment that bidding those values would produce.\par
\end{samepage}

\begin{table}[!htb]
\caption{Recorded net reward in dollars per 1,000 xRouteBench test queries. Each assignment earns the chosen provider's recorded score times \$0.002, less its token expense. The paired intervals use 5,000 query resamples within family, holding estimates, policies and family shares fixed.}
\label{tab:frozen-policy}
\centering\small\setlength{\tabcolsep}{4pt}
\begin{tabular}{@{}lrrrrrl@{}}
\hline
 & & \multicolumn{2}{c}{Direct routing} & \multicolumn{2}{c}{Bidding} & \\
\cline{3-4}\cline{5-6}
Family & Queries & Historical & Highest value & Fixed prior & DRO & DRO $-$ fixed [95\% interval]\\
\hline
Coding      &   516 & 1.1052 & 1.2092 & 1.2051 & 1.2053 & $+0.0002\;[-0.0001,+0.0007]$\\
Mathematics & 1,013 & 1.1766 & 1.2645 & 1.2342 & 1.2439 & $+0.0097\;[-0.0082,+0.0275]$\\
Knowledge   & 2,200 & 1.5193 & 1.5102 & 1.4567 & 1.4365 & $-0.0202\;[-0.0288,-0.0122]$\\
All queries & 3,729 & 1.3689 & 1.4018 & 1.3614 & 1.3522 & $-0.0093\;[-0.0163,-0.0026]$\\
\hline
\end{tabular}
\end{table}

Routing to the highest estimated value earned the most recorded reward overall. Bid shading changed who served some requests, and both bidding policies earned less than that direct rule. Their differences from the historical router have paired intervals that span zero. Switching from the fixed prior to robust bidding cost just under one cent per 1,000 queries, driven by knowledge requests. Most of that loss came from differences between predicted and recorded rewards on the changed assignments (Appendix~\ref{app:frozen-policy}).

\section{Discussion}
Applying the sharp bound to a future market requires information about \emph{joint} competition after each provider observes its own value. Winning depends on the bids of all rivals on the same request, including any ties. Even if the true and plausible conditional laws factor across rivals, multiplying a marginal coverage guarantee $\gamma$ for each rival yields a joint guarantee of $\gamma^{n-1}$. As more providers enter, the guarantee that follows from marginal information alone can therefore become weak. The sharpness construction at positive coverage uses correlated rivals, and the sharp guarantee for independent values at intermediate coverage remains open.

Historical forecasts can miss joint value profiles even when individual provider values are familiar. For the cost-diverse trio, $1{,}034$ of $3{,}729$ test queries combined values in ways absent from calibration. With five value levels that count fell to $30$, yet each family still contained a rival event with zero forecast probability. Even a forecast within total variation distance $\rho$ of the true conditional law can assign zero probability to a rival event of true probability at most $\rho$. Adding one total pseudocount to each historical component spread positive probability across the entire grid. This gave positive empirical coverage in all nine xRouteBench markets, but each market still had a test conditional law outside its forecast segment (Appendix~\ref{app:frozen-policy}). The coverage theorem therefore supplies no welfare guarantee for the held-out empirical laws. Whether the forecasts contain the population laws for future requests remains open.

Our model treats each task as a separate auction, assumes that providers know their own expected net reward, and restricts bids to that value or less. When serving one request uses capacity needed for another, a provider's incentive to raise its bid would include the work it might have to turn away. In the experiments we estimate stand-alone task values from benchmark responses, specify the providers' forecasts and simulate their bids. The profit checks certify the profiles we find for those games. How providers form forecasts, learn their own values or bid on a live service remains an empirical question.

\section{Conclusion}
We established the sharp welfare guarantee for first-price agentic markets across the full range of probability coverage, from truth inclusion alone to the common-prior case. For finite value sets and continuous bids, we also proved that approximate robust equilibria exist at every positive profit tolerance and quantified the welfare cost of that tolerance. Finally, we used the incentives to bid for tasks won by weaker rivals to obtain stronger welfare guarantees in all eleven markets we constructed from model evaluations. In those same markets, switching from one forecast to several raised the welfare of the bidding profiles we found in some task mixes and lowered it in others. A provider chooses its bids to protect its own profit, and the resulting assignment can still send a task to a less capable model.

\bibliographystyle{ACM-Reference-Format}
\bibliography{robust-agentic-markets}

\appendix
\section{Auxiliary proofs for bidding and welfare}\label{app:raise}
\begin{proof}[Proof of Lemma~\ref{lem:raise} and Theorem~\ref{thm:approx-poa}]
Fix $0<\kappa\le1$ and an interim $\varepsilon$-robust equilibrium, with $\varepsilon\ge0$. Condition on a type $V_i=v>0$ of positive probability. For $0\le b<v$, couple the prescribed bid $B_i$ with the feasible deviation $B'_i=\max\{B_i,b\}$ against the same rival bids. Write $u,u'$ for their profits and $d=1-b/v$. If the bid is unchanged, $u'=u\ge du$. If it is raised, every original win or tie for highest bid becomes a strict win, with $v-b\ge d(v-B_i)$. An original loss earns zero. Thus $u'-du\ge0$ for every bid profile.

Let $L=\min_{Q\in\cA_i(v)}\E_Q u$ and $U=U_i(v)=\E_{P_i}u$, with expectations over rival values and bid randomization. Applying coverage to the nonnegative difference under each plausible law gives
\[
 L+\varepsilon\ \ge\ \min_{Q\in\cA_i(v)}\E_Q u'
 \ \ge\ dL+\kappa(\E_{P_i}u'-dU).
\]
Truth inclusion gives $L\le U$. Since $1-d\ge0$ and the deviation wins outright whenever $R<b$, rearranging yields
\[
 D_v(b)U+\varepsilon\ \ge\ \kappa\E_{P_i}u'
 \ \ge\ \kappa(v-b)\Pr(R<b\mid V_i=v),
 \qquad D_v(b)=1-d+\kappa d.
\]
For $\varepsilon=0$, division by $D_v(b)=\kappa+(1-\kappa)b/v>0$ gives Lemma~\ref{lem:raise}.

For $\varepsilon>0$, divide by $D_v(b)g_v(b)=\kappa(v-b)$ and integrate from zero to $p_\kappa v$. The weights $1/g_v(b)$ integrate to one as in Theorem~\ref{thm:welfare}. The probability on the right integrates to the expected revenue shortfall, giving
\[
 U+\frac{\varepsilon}{\kappa}\int_0^{p_\kappa v}\frac{db}{v-b}
 \ \ge\ \E[(p_\kappa v-R)_+\mid V_i=v].
\]
The second term is $C_\kappa\varepsilon$. At $v=0$ the shortfall is zero. Averaging over values and summing over bidders as in \eqref{eq:interim} gives $\E W+nC_\kappa\varepsilon\ge p_\kappa M(P)$. Every step before averaging used only the profit error of the single type under consideration, so averaging type-specific bounds replaces $n\varepsilon$ by $\sum_i\E[\varepsilon_i(V_i)]$. By \eqref{eq:sharp}, $-\log(1-p_\kappa)=\kappa+(1-\kappa)p_\kappa\le1$, so $C_\kappa\le1/\kappa$. Nonnegative welfare gives the floor of zero.
\end{proof}

\paragraph{The direct coverage-discount benchmark.}
At an exact equilibrium, condition on $V_i=v>0$ with positive true probability. A fixed bid $0\le b<v$ wins whenever $R<b$. Truth inclusion, optimality and coverage give $U_i(v)\ge\kappa(v-b)\Pr(R<b\mid V_i=v)$. For $\kappa>0$, put $c=1-e^{-\kappa}$. Since $\int_0^{cv}db/[\kappa(v-b)]=1$, integrating and summing as in \eqref{eq:interim} gives $\poa\ge c$. For $0<\kappa<1$, substituting $c$ in the increasing left side of \eqref{eq:sharp} gives $\kappa-(1-\kappa)c<\kappa$, hence $c<p_\kappa$.

\paragraph{Why a positive tolerance can be necessary.}
Consider known values $(1,0)$ and uniform tie-breaking. The second bidder bids zero. The first earns $1/2$ at zero and $1-b$ at each $b>0$. No pure or mixed bid attains its supremum profit of one, so this market has no exact equilibrium.

\begin{proof}[Proof of Theorem~\ref{thm:exist}]
Fix $0<h\le\varepsilon$ and temporarily restrict each type to the finite grid
\[
 B_i^h(v_i)=\{0,h,\ldots,h\lfloor v_i/h\rfloor\}.
\]
The strategy space is a finite product of probability simplexes. Expected profit is jointly continuous in the strategies and $Q$, and affine in the bidder's own bid distribution at each type. Minimizing over the compact ambiguity set preserves continuity and gives a concave objective in that distribution. The typewise best responses therefore have nonempty convex values and closed graph. Kakutani's fixed-point theorem therefore gives an exact robust equilibrium $\sigma^h$ on the grid. Kajii and Ui~\cite[Proposition~1]{kajii} use this argument for finite games with multiple priors. Aghassi and Bertsimas~\cite[Theorem~6]{aghassi} use it for games with uncertain payoff matrices.

Against opponents using this common grid, round any real deviation $b\le v_i$ up to $r_h(b)=h\lceil b/h\rceil$ when this is feasible, and otherwise set $r_h(b)=0$. A feasible upward rounding preserves any win and raises payment by less than $h$. If it is infeasible, then $v_i-b<h$, so the original bid earns at most $h$, whereas bidding zero earns a nonnegative profit. Consequently, pointwise in rival bids,
\[
 u_i(v_i,r_h(b),b_{-i})\ge u_i(v_i,b,b_{-i})-h.
\]
For any mixed deviation $a$, let $a^h$ be its rounded bid distribution. Taking expectations under each $Q$ and then minima gives
$L_i(a^h,\sigma^h_{-i}\mid v_i)\ge L_i(a,\sigma^h_{-i}\mid v_i)-h$.
Grid optimality implies that $\sigma^h$ satisfies \eqref{eq:equilibrium} against every continuous mixed deviation with tolerance $h\le\varepsilon$.
\end{proof}

\section{Proof of the matching construction}\label{app:tight}
\phantomsection\label{proof:tight}
\begin{proof}[Proof of Proposition~\ref{prop:tight}]
Fix $\kappa\in[0,1]$ and an integer $N\ge1$, and set $h=1/N$. At positive coverage, put $p=p_\kappa$, $g=g_1$ and $a=g(p)$. Let $X\in[0,p]$ have distribution function
\begin{equation}
 F(t)=\frac{a}{g(t)}=a+\frac{a}{\kappa}\frac{t}{1-t},
 \qquad 0\le t\le p.
 \label{eq:extremal}
\end{equation}
Since $g$ decreases from one to $a$ on $[0,p]$, this is a valid distribution with mass $a$ at zero and $F(p)=1$. Put $T=h\lceil X/h\rceil$. At zero coverage, take $T=1$ with probability $h/2$ and $T=h/2$ otherwise. In both cases the values are $(1,T,T)$, so $M(P)=1$. The bids are $(0,T,T)$, and bidder 1 wins ties whenever it is a highest bidder.

Each rival's ambiguity set is the singleton law fixing bidder 1's value at one and its twin's value at its own. Include type 1 in both rivals' finite type sets, with bid 1, even if it has zero true probability. At every rival type, bidding value earns zero and every lower bid loses to the twin, so the prescribed bid is a best response.

Let $P_{\rm r}$ be the law of $(T,T)$. Bidder 1's ambiguity set is the segment joining $P_{\rm r}$ to an adverse law $Q^\star$. At $\kappa=0$, take $Q^\star$ to put all mass on $(1,1)$. Every feasible bid earns zero under this forecast, so bidding zero is a robust best response. A rival always wins, giving $\E W=\E T=h-h^2/4\le h$. At positive coverage set
\[
 Q^\star=\kappa P_{\rm r}+(1-\kappa)
       [a\delta_{(0,0)}+(1-a)\delta_{(1,1)}],
\]
where $\delta_{(t,t)}$ is a point mass at $(t,t)$. The segment includes the truth and every law on it dominates $\kappa P_{\rm r}$. The rivals' singleton laws satisfy \eqref{eq:dom} at every value of positive true probability.

Bidding zero earns $a$ under both endpoint laws and hence under every law on the segment. Against $Q^\star$, rounding any real bid $b\in[0,1]$ down to $h\lfloor b/h\rfloor$ preserves its winning events and weakly increases its profit because all rival bids are multiples of $h$ and bidder 1 wins ties. At a positive grid bid $b\le p$, $\Pr(T\le b)=F(b)$, so its profit is
\[
 (1-b)[\kappa F(b)+(1-\kappa)a]=a.
\]
At a grid bid $p<b<1$, its profit is at most
\[
 (1-p)[\kappa+(1-\kappa)a]=a,
\]
and bid 1 earns zero. Thus the same $Q^\star$ bounds every pure bid's profit by $a$. Linearity gives the same bound for every mixed deviation, so the prescribed strategies form an exact robust equilibrium.

Bidder 1 wins exactly when $T=0$, an event of probability $a$, and a rival of value $T$ wins otherwise. Hence $\E W=a+\E T$. The normalization in Theorem~\ref{thm:welfare} gives
\[
 a+\E X=a+\int_0^p(1-F(t))\,dt
       =p+a-a\int_0^p\frac{dt}{g(t)}=p.
\]
Since $0\le T-X<h$, the claimed welfare bound follows.
\end{proof}

\section{Experimental construction and numerical protocol}\label{app:experiments}

\subsection{Beliefs, coverage and equilibrium certification}\label{app:experimental-metric}
The bid-switch and model-serving experiments use uniform ties and joint value laws $P_w=wF_C+(1-w)F_S$. Bidders condition on their own value and any public category after mixing the joint laws. Across evaluation weights we keep fixed-prior and DRO strategies fixed and recompute informed strategies at each truth.

On finite support, the largest coverage coefficient at a bidder type is the smallest forecast-to-truth probability ratio over forecasts and rival profiles with positive true probability. If the forecast set is the convex hull of a finite list of laws, it suffices to check those laws because the ratio is linear in the forecast. Here each conditional mixture traces a segment. Taking the minimum over its endpoints and over bidder types gives the largest common coverage coefficient at truth $w$ in a category,
\[
 \kappa(w)=
 \min_{\substack{i,v,t_{-i}:\\P_w(v,t_{-i})>0}}
 \min_{z\in\{w_-,w_+\}}
 \frac{P_z(t_{-i}\mid V_i=v)}{P_w(t_{-i}\mid V_i=v)} .
\]
Where truth inclusion holds, we compute the guarantee in each category and pool using its share of optimal welfare. Table~\ref{tab:embed-guarantees} reports the minimum $\kappa$ across categories.

Annealed entropic mirror-prox searches use bid spacing $0.002$ and tolerance $\varepsilon=0.0025$ on the standard grid, and $0.0005$ and $0.00075$ on the finer grid. To certify a candidate against continuous mixed deviations, we compute payoff vectors at zero, at feasible rival bid atoms and in the right limits above atoms below the bidder's value. Between atoms, winning probability is constant and profit falls as the bid rises. A linear program chooses the mixture of these vectors with the highest worst-case profit over the conditional endpoints. The largest gain across bidders and types must be at most $\varepsilon$.

\paragraph{Numerical check of the matching construction.}
For Figure~\ref{fig:sharp-validation}, deviation gains were below $10^{-12}$ across 250 constructions. A separate auction evaluator checked welfare and all types' deviations in 15 smaller cases.

\paragraph{An allocation bound for a specified market.}
Let $a_j(s)$ be provider $j$'s winning probability at profile $s$, including profiles of zero true probability. Fix bidder $i$, value $v$, and threshold $0\le t<v$. For rival profile $h$, write $s=(v,h)$ with $v$ in position $i$ and let $q^-(h),q^+(h)$ be the minimum and maximum probabilities of $h$ across $\cA_i(v)$. Every interim $\varepsilon$-robust equilibrium satisfies
\begin{equation}
 (v-t)\sum_h q^-(h)\sum_{j:\,s_j\le t}a_j(s)
 \ \le\ t\sum_h q^+(h)a_i(s)+\varepsilon .
 \label{eq:allocation-raise}
\end{equation}
Raising bids below $t+\delta<v$ wins outright whenever the original winner is worth at most $t$, gaining $v-t-\delta$. It keeps original wins at additional cost at most $t+\delta$. The gain is nonnegative on other losses. The probability bounds thus give a lower bound on the gain under every forecast. This lower bound must be at most $\varepsilon$ by robust equilibrium, which gives \eqref{eq:allocation-raise} as $\delta\downarrow0$.

Minimize $\sum_s P(s)\sum_j s_j a_j(s)$ over nonnegative $a_j(s)$ summing to one at each profile, subject to \eqref{eq:allocation-raise} at each bidder, type and rival value $t<v$. Between rival values the constraint weakens as $t$ increases. Every equilibrium allocation is feasible, so the minimum divided by $M(P)$ lower-bounds \eqref{eq:poa} even if the forecasts omit the evaluation law. Dropping the incentive constraints recovers the lowest-value assignment. We compute $q^-,q^+$ from the conditional endpoints and verify the dual lower bounds in Table~\ref{tab:market-details} with rational arithmetic before rounding down.

\paragraph{Searching for low-welfare equilibria.} In each of 15 category games, we centered type-$v$ bids at $\min\{v,v_{\max}-v\}$ or at $v$ times the allocation program's winning probability conditional on that type. Here $v_{\max}$ is the highest value in the game. We ran both starts at two entropy temperatures. Independent checks certified all 30 standard-temperature runs and 12 of 30 colder runs at tolerance $0.0025$.

\subsection{Controlled shifts in rival values}\label{app:synthetic-laws}
On the shared rival values $T=(0,1/2,1)$, the component masses are $F_C=(0.42,0.02,0.56)$ and $F_S=(0.02,0.62,0.36)$. The fixed prior uses $w=0.7$. Robust bidders use $[0.5,0.9]$, with minimum coverage $1/4$ across truths in that interval.

When the twins bid $T$, bidding lower loses to the twin and bidding $T$ earns zero. Write $q_t=P_w(T=t)$. Bids just above zero and $1/2$ have limiting profits $q_0$ and $(q_0+q_{1/2})/2$. The low bid's advantage is $(w-0.6)/2$. Equalizing profit at the robust endpoints puts probability $1/5$ on the low bid and $4/5$ on the high bid in the limit.

We swept 31 weights using random shading and a low-bidding start against rivals bidding their values. The controls added $1\%$ uniform mass and tested independent rival draws with probability $10\%$, random cyclic permutations of provider identities with probability $15\%$, and both perturbations together. At $w=0.5$, the robust gain persisted in those cases. Moving the component laws halfway toward the fixed-prior mixture nearly eliminated it. All 27 control searches that initially missed their tolerances were retried from saved policies and independently certified at their original tolerances.

\subsection{EmbedLLM values and competition shifts}\label{app:embed-construction}
From EmbedLLM's \texttt{test.csv}~\cite{embedllm-data} we use Qwen1.5-7B-Chat, DeepSeek-Math-7B-Instruct and DeepSeek-Coder-6.7B-Instruct on Massive Multitask Language Understanding (MMLU), Graduate-Level Google-Proof Q\&A (GPQA) and Math. These categories contribute 1,241 estimation, 379 calibration and 407 evaluation prompts.

We average repeated correctness labels into $y_{ij}$ for provider $i$ and prompt $j$. For query $x$, take up to 16 labelled neighbours $\mathcal N_i(x)$ by cosine similarity on term frequency--inverse document frequency vectors fitted on all 1,800 estimation texts, excluding exact matches. We use the category's estimation pool when it has at least 18 labelled prompts for the provider and the full pool otherwise. From $\widehat q_i(x)=(1+\sum_{j\in\mathcal N_i(x)}y_{ij})/(2+|\mathcal N_i(x)|)$ we subtract model-size cost proxies $(0.007,0.007,0.0067)$ in provider order, floor at zero and round to the nearest $0.05$.

Within each category, we compute the top-two gap or provider-1 margin from unrounded net values. We center it at the estimation median, divide by the larger of half the estimation interquartile range and $0.05$, and clip to $[-1,1]$ to get $z_j$. For $n$ prompts in a split and category, the component masses are
\[
 f_\pm(j)=0.98\,\frac{\exp(\pm12 z_j)}{\sum_{k=1}^{n}\exp(\pm12 z_k)}
                 +\frac{0.02}{n}.
\]
Pooling $f_-$ and $f_+$ by rounded value profile gives $F_C$ and $F_S$. We use category shares from estimation, select the stress mix on calibration and rebuild the laws on evaluation prompts. Each treatment has one certified start per category at each reported resolution. The intervals use 2,000 paired resamples of prompt groups within category, rebuilding the tilted laws with values, profiles and the selected mix held fixed.

\begin{table}[htbp]
\caption{EmbedLLM auctions at the calibration-selected weight $w=0.9$. Gain is DRO minus fixed-prior efficiency in percentage points. The paired bootstrap holds estimated values, the shift and the certified profiles fixed. The floor pools category-specific guarantees from Theorem~\ref{thm:approx-poa} at profit tolerance $0.0025$ (standard) or $0.00075$ (finer).}
\label{tab:embed-guarantees}
\centering\small\setlength{\tabcolsep}{4pt}
\begin{tabular}{@{}lrrrcrr@{}}
\hline
 & \multicolumn{3}{c}{Found efficiency (\%)} & \multicolumn{1}{c}{DRO gain (pp)} & \multicolumn{2}{c}{DRO guarantee}\\
\cline{2-4}\cline{6-7}
Scenario / search & Informed & Fixed & DRO & Gain [95\% interval] & Min.\ $\kappa$ & Floor (\%)\\
\hline
Gap / standard & 99.67 & 99.17 & 99.29 & $+0.12\;[-0.11,\,0.36]$ & 0.0258 & 8.60\\
Margin / standard & 98.50 & 98.22 & 98.52 & $+0.30\;[0.03,\,0.60]$ & 0.0226 & 7.10\\
Margin / finer & 98.69 & 98.44 & 98.88 & $+0.44\;[0.19,\,0.72]$ & 0.0226 & 15.32\\
\hline
\end{tabular}
\end{table}

\subsection{Sensitivity to the ambiguity interval}\label{app:ambiguity-width}
After examining both EmbedLLM shifts, we selected the margin market and tested $[0.7-0.6r,\,0.7+0.2r]$ for $r\in\{0,0.25,0.5,0.75,1\}$, holding values, component laws and tolerance fixed. We used three certified starts per category for each interval. Widening the interval also moves its midpoint. At $w=0.7$ both coverage guarantees weaken. Comparing the widest interval with the fixed prior, the lowest certified efficiency rises slightly at $w=0.9$ and falls slightly at $w=0.1$.

\subsection{A second dataset with heterogeneous providers}\label{app:xroute}
In xRouteBench's \texttt{llmrouter\_generic} track~\cite{xroutebench-data}, we use 3,590 distinct estimation prompts and 897 calibration prompts from training, and 3,729 released test prompts. The estimation data define three trios. GPT-OSS-120B, Mistral-Small-3-24B-Instruct and Qwen3-Coder-Next have similar scores. GPT-OSS-20B, Qwen2.5-7B-Instruct-Turbo and Cogito-v2.1-671B span low, median and high serving costs. Qwen2.5-7B-Instruct-Turbo, Llama-4-Maverick and RNJ-1-Instruct have different domain strengths.

We predict scores and expenses from 32 nearby estimation queries in the same task family, with the neighbour count chosen on calibration. Expenses use token counts and the input and output prices in \texttt{llm\_candidates}. The game value is the predicted score less predicted expense in reward units (\$0.002 per unit), clipped to $[0,1]$ and rounded to the nearest $0.05$.

Bidders observe their value and task family. Within each family, we mix a benchmark subgroup with the remaining benchmarks. The subgroups are Mostly Basic Programming Problems (MBPP) for coding, Grade School Math 8K (GSM8K) for mathematics and MMLU plus MMLU-Pro for knowledge. The fixed prior uses the training share clipped to $[0.1,0.9]$, while robust bidders allow $[0.05,0.95]$. We fit both component laws and solve for bids on the evaluation queries for Table~\ref{tab:xroute}. In coding, $500$ of $516$ prompts come from MBPP. In each trio, a conditional event has lower probability under the evaluation law than under either forecast endpoint. For example, at value $0.65$ in the different-cost trio, provider~2 faces two zero-valued rivals with probability $0.170$ under the evaluation law and at least $0.252$ under the forecasts.

\begin{table}[htbp]
\caption{Change in estimated-value efficiency under robust bidding relative to the fixed training prior, in percentage points, at the observed xRouteBench subgroup shares. Each comparison uses the lowest efficiency among three certified profiles per treatment at the standard tolerance.}
\label{tab:xroute}
\centering\small
\begin{tabular}{@{}lrrr@{}}
\hline
Provider trio & Coding & Mathematics & Knowledge\\
\hline
Different costs & $+0.472$ & $+0.155$ & $+0.058$\\
Similar average scores & $-0.096$ & $-0.220$ & $+0.019$\\
Different domain strengths & $-0.029$ & $+0.272$ & $-0.044$\\
\hline
\end{tabular}
\end{table}

For the different-cost trio, a higher score reward (\$0.008) reverses the estimated-value gain in mathematics. A finer grid and smaller tolerance reverse its small gain in knowledge. On recorded reward at the main reward scale, six of nine paired $95\%$ intervals include zero. Intervals use 1,000 paired resamples with fitted values, subgroup weights and profiles held fixed.

\subsection{Evaluating policies fitted on historical queries}\label{app:frozen-policy}
For the cost-diverse trio, we constructed both laws on calibration queries using values fitted on estimation records. The forecasts used the same training share and robust interval as above. All 18 starts passed the standard tolerance. Within each family and treatment, we froze the least efficient start at the nominal mix, breaking ties by seed. An unseen own value uses the nearest lower observed type's policy, or bids zero if none exists. This affected 23 test queries. Excluding the five test questions whose normalized stems match historical prompts leaves the rounded pooled comparison unchanged.

\paragraph{Accounting for changes in recorded reward.} Let $d_i$ be the change in provider $i$'s winning probability from switching to DRO. Write $g_i$, $h_i$ and $y_i$ for its game value, unrounded predicted net reward and recorded net reward in dollars. On each query,
\[
  \sum_i d_i y_i = \sum_i d_i g_i + \sum_i d_i(h_i-g_i) + \sum_i d_i(y_i-h_i).
\]
The terms account for the change at game values, the effect of undoing clipping and rounding, and the difference between predictions and recorded outcomes. We computed each term and its paired interval by family and across all queries. The last term accounts for most of the pooled loss. One recorded outcome per provider and query leaves prediction error and outcome variation combined.

\paragraph{Support and truth inclusion on the test panel.} We re-rounded the clipped predictions at $L\in\{21,11,5,3,2\}$ equally spaced levels. We compared raw calibration counts with one pseudocount per component spread uniformly over all $L^3$ profiles. We used raw test frequencies at every resolution. At each type we checked coverage against both historical conditional endpoints and tested truth inclusion by minimizing total variation from the test conditional law to their segment, with tolerance $10^{-10}$. A missing rival profile at a known type suffices to certify zero coverage.

At the original resolution, every market had zero coverage without smoothing and positive coverage with it. Coarsening alone recovered positive coverage in some markets. At every resolution, each market had a test conditional law outside its forecast segment, with or without smoothing. At three levels, for example, when provider~2 in the cost-diverse mathematics market had value one, both rivals had value one half on $64.5\%$ of test queries. Both raw historical endpoints gave that event probability $50.9\%$.

\end{document}